\documentclass{aa}
\usepackage{graphicx}
\usepackage{txfonts}
\usepackage{amsmath}
\usepackage{gensymb}
\usepackage{xcolor}
\usepackage{subfig}
\usepackage{caption}
\usepackage{array}
\usepackage{siunitx}

\makeatletter
\renewcommand{\fnum@table}{\textbf{Table~\thetable}}
\makeatother

\makeatletter
\renewcommand{\fnum@figure}{\textbf{Fig.~\thefigure}}
\makeatother
\newcommand{\pkg}[1]{\texttt{#1}}
\usepackage{textcomp}
\usepackage{xcolor}

\definecolor{darkgreen}{rgb}{0.0,0.5,0.0}

\usepackage{hyperref}
\begin{document}

   \title{Alignments in the emptiest regions of the universe: intrinsic alignments of galaxies around voids in the \pkg{FLAMINGO} simulations}

  \author{A. Herle \inst{1}
  \and P. Vielzeuf \inst{2}
  \and N. E. Chisari \inst{3, 1}
  \and H. Hoekstra \inst{1}}

   \institute{Leiden Observatory, Leiden University, Niels Bohrweg 2, 2333 CA, Leiden, the Netherlands\\
              \email{herle@strw.leidenuniv.nl}
         \and Aix-Marseille Université, CNRS/IN2P3, CPPM, Marseille, France
         \and
              Institute for Theoretical Physics, Utrecht University, Princetonplein 5, 3584 CC, Utrecht, the Netherlands\\
             }
\titlerunning{IA around voids in the \pkg{FLAMINGO} simulations}
\authorrunning{A. Herle et al.}

 
  \abstract
  {Voids are the most underdense regions of the universe, and their statistics can be probed using weak gravitational lensing. This makes voids an interesting probe for cosmology, because they are thought to be less susceptible to baryonic and non-linear effects than other late-time cosmological probes. However, galaxies align with respect to void centres, analogous to intrinsic alignments (IA) around overdensities. Previous work has shown that IA can bias void statistics, such as the void abundance, at the 15 per cent level, thus necessitating a better understanding of this signal using simulations. We select a void and Luminous Red Galaxy (LRG) sample from the \pkg{FLAMINGO} simulations, and present the first measurement of the void-galaxy alignment signal in hydrodynamical simulations. We model this signal to place constraints on the void-galaxy alignment amplitude, $A_{\mathrm{v}}$, and the void bias, $b_{\mathrm{v}}$, as a function of void radius, $R_{\mathrm{v}}$. We find that $b_{\mathrm{v}}$ decreases with increasing $R_{\mathrm{v}}$, with $b_{\mathrm{v}}$ becoming negative around $R_{\mathrm{v}} \sim 20 \ h^{-1}\mathrm{Mpc}$, consistent with previous gravity-only simulation results. Additionally, we find that $A_{\mathrm{v}}$ decreases only mildly with $R_{\mathrm{v}}$, and that using the same alignment amplitude for galaxies inside and outside voids is sufficient to describe the signal. We also show, for the first time, the variation of $A_{\mathrm{v}}$ and $b_{\mathrm{v}}$ with baryonic feedback, finding negligible impact. Our results indicate that potential joint modelling of the void-galaxy alignment signal with void statistics could provide a path towards mitigating this bias.}

   \keywords{clusters --
                dark matter --
                large scale structure
               }

   \maketitle
%

\section{Introduction}

The correlation of source galaxy shapes due to the gravitational lensing of intervening matter is called weak gravitational lensing. Weak lensing (WL) has emerged as one of the key cosmological probes in modern cosmology, due to its sensitivity to the expansion history as well as the total matter content of the universe. As a late-time probe, it is highly complementary to early-universe probes like the Cosmic Microwave Background (CMB) \citep{Planck2020}. The goal of WL experiments is to constrain cosmological parameters by measuring correlations of galaxy shapes and positions. Surveys like the Dark Energy Survey \citep[DES, ][]{Abbott2018, Abbott2026}, Hyper Suprime-Cam \citep[HSC, ][]{Sugiyama2023} and the Kilo-Degree Survey \citep[KiDS, ][]{Heymans2021} have already used WL to provide first constraints on cosmology. The next generation of wide-field surveys, such as \textit{Euclid} \citep{Laureijs2011, Mellier2025}, Legacy Survey of Space and Time \citep[LSST, ][]{LSST2009, Ivezic2019} and the Nancy Grace Roman Space Telescope \citep{Akeson2019} will provide unprecedented amounts of high quality data to further explore questions regarding the nature of dark energy and dark matter.

The gravitational lensing signal is sensitive to the total matter distribution of the universe, and as such, it not only provides a window to study overdense structures, such as galaxy clusters, but also to underdense regions of the cosmic web. While overdensities act as converging gravitational lenses, underdensities produce a diverging lensing signal, resulting in a characteristic distortion of background galaxy shapes \citep{Krause2013, Sanchez2017, Fang2019}. Cosmic voids, the most underdense regions of the universe, therefore provide a complementary avenue for studying the matter distribution through weak gravitational lensing. They can be detected as minima in the lensing convergence field, and void statistics (e.g. the void size function and density profiles; see \citealt{Contarini2026} for a full list) are in the linear regime and thus nearly insensitive to baryonic and non-linear physics. Therefore, they can be modelled completely within linear theory, allowing void cosmology to emerge as a complementary cosmological probe \citep[see][for a recent review]{Contarini2026}. Moreover, several scientific questions can be answered uniquely with voids, for example: tests of general relativity \citep{Barreira2015, Baker2018, Cautun2018}, dark matter \citep{Acari2022}, neutrino models \citep{Massara2015, Banerjee2016, Kreisch2019, Schuster2019, Xu2026}, Alcock-Paczy\`nski test \citep{Sutter2014b, Radinovic2024} and galaxy evolution \citep{vandeWeygaert2016, VallesPerez2021}.

The increasing statistical power of upcoming galaxy surveys will allow void-based statistics to be measured with unprecedented precision. However, extracting unbiased cosmological information from these measurements requires accurate modelling of the underlying observables and their associated systematics. In particular, when using galaxy shapes to measure the lensing signal, one must account for contributions to the observed shape correlations that are not caused by gravitational lensing itself. Intrinsic alignments (IA) are one such systematic that needs to be modelled for ongoing WL surveys. Galaxies that interact gravitationally with each other may have correlated shapes, in a way that mimics the shear signal. If not modelled correctly, IA can severely bias cosmological parameters, thus jeopardising ongoing surveys \citep{Hirata2004, Hirata2007, Joachimi2011, Chisari2015b, Samuroff2024}. 

The physical mechanisms responsible for galaxy alignments are not exclusive to overdense environments. Just as galaxies exhibit preferential orientations around overdensities, they can be aligned (or anti-aligned) with voids. Although voids are less susceptible to the non-linear processes that complicate the interpretation and analysis of galaxy-galaxy lensing, their lensing signal is still susceptible to IA. IA is well-established as a systematic in conventional weak-lensing studies, and has been studied both in observations \citep{Navarro-Girones2026, Paviot2026b} and simulations \citep{Chisari2015, Piras2018, Herle2026a, Herle2026b}; however, their impact on void lensing statistics is largely unexplored. Using the Millennium TNG simulations, \citet{Ferlito2026} quantified the impact of IA on void cosmology. They found that IA can contaminate WL void statistics, notably the void-size function, with IA inducing an $\approx$ 15 per cent increase in the abundance of large voids. By introducing correlations in the convergence field, IA can also increase peak clustering and lead to an over-abundance of small voids by $\approx$ 20 per cent. For void profiles, IA deepens void interiors and enhances void edges by an $\approx$ 5 per cent \citep{Ferlito2026}. 

Modelling IA in void lensing statistics is therefore crucial to mitigate biases in the resulting cosmological parameters. Quantifying and mitigating this bias therefore requires a robust characterisation of the underlying void-galaxy alignment signal. Observational and simulations-based studies of this signal are limited, with only some work in the literature regarding void-galaxy alignments. \citet{Slosar2009} reported no significant spin orientations around voids for disc galaxies in SDSS, whereas both \citet{Trujillo2006} and \citet{Varela2012} detected disc alignments around voids at $\sim3 \sigma$ and $\sim2.6 \sigma$, respectively. These studies were limited to disc galaxies, but the contribution of red galaxies to the IA signal is also important.  \citet{dAssignies2022} were the first to develop theoretical models for the galaxy alignment signal around voids directly, and applied them to red galaxies in the SDSS data. Given the low statistics of this study, they were limited to a 1.5-2$\sigma$ detection of this signal. This was followed up using the Flagship simulation \citep{Castander2025}, where \citet{Vielzeuf2026} showed the first statistically significant detection of the void-galaxy alignment signal in gravity-only simulations. Most recently, \citet{Murray2026} established a firm detection of blue disc and red spheroid alignments around underdensities in the matter field by combining SPHEREx spectrophotometry with DESI Legacy Imaging Surveys. They found a prominent linear term for both and they showed that the alignment amplitude of galaxies changes sign between overdense and underdense regions.

Given the precision requirements of \textit{Euclid}, LSST and Roman, a better understanding of IA contamination in void lensing statistics is essential. In this work, we extend previous studies by presenting, for the first time, the void-galaxy alignment signal in hydrodynamical simulations. Using the state-of-the-art \pkg{FLAMINGO} suite \citep{Schaye2023}, we characterise the dependence of the void-galaxy alignment signal on void radius as well as on baryonic physics, and further study differences in alignment amplitude for galaxies inside and outside voids. 

We describe the \pkg{FLAMINGO} suite of simulations used in this work in Sect. \ref{sect:flamingo}. In Sect. \ref{sect:formalism}, we describe the formalism and modelling of the void-galaxy alignment signal. In Sect. \ref{sect:data}, we describe the void and galaxy sample, and in Sect. \ref{sect:results} we present our findings.

\section{\pkg{FLAMINGO} simulations}
\label{sect:flamingo}

Throughout this paper, we used the output of \pkg{FLAMINGO}, which is a public Virgo consortium project presented in \citet{Schaye2023} and \citet{Kugel2023}, with the data release outlined in \citet{Helly2026}. \pkg{FLAMINGO} is a large suite of cosmological structure formation simulations that encompass variations in cosmology, baryonic feedback and numerical resolution. The simulations were performed with the SWIFT hydrodynamics code \citep{Schaller2024}. For details regarding the neutrino treatment and implementations of radiative processes, star formation, stellar mass loss and enrichment, stellar and AGN feedback and black-hole growth, we refer the reader to \citet{Schaye2023}. 

In this paper, we made use of both the 1 Gpc and 2.8 Gpc box-size runs. Our baseline is the 2.8 Gpc run, with the fiducial feedback variation of the \pkg{FLAMINGO} suite. The larger box-size gives us better statistics, whereas the 1 Gpc box allows us to test the impact of feedback on our results. The effect of resolution on halo shapes and orientations was explored by \citet{Herle2025}, and in this work we use only the runs with the fiducial resolution of $m_{\mathrm{CDM}} = 5.65 \times 10^9 \ \mathrm{M}_{\odot}$. For the 2.8 Gpc baseline run, the number of baryonic particles $N_\mathrm{b}$ is 5040$^3$, and for the 1 Gpc runs, it is 1800$^3$. The cosmology is $\Lambda$CDM with $h$ = 0.681, $\Omega_{\mathrm{m}} = 0.306$, $\Omega_{\Lambda} = 0.694$, $\Omega_\mathrm{b} = 0.0486$,  $\Sigma m_\nu \mathrm{c}^2 = 0.06$eV, $A_\mathrm{s} = 2.099 \times 10^{-9}$, $n_{\mathrm{s}} = 0.967$, $\sigma_8 = 0.807$, $\Omega_{\nu} = 1.39\times 10^{-3}$. 

The 1 Gpc runs have identical initial conditions, but vary the feedback prescriptions. As the observations to which the models were calibrated have uncertainties, several feedback variations were created by calibrating the sub-grid parameters to low-redshift cluster gas fractions, $f_{\mathrm{gas}}$, or galaxy stellar mass functions, $M^*$, that are shifted away from their fiducial values, as described by \citet{Kugel2023}. Each variation was defined with respect to the observable it was calibrated to, i.e. the number of standard deviations by which the observed stellar masses and cluster gas fractions were shifted prior to calibrating the sub-grid parameters. For example, `fgas$+2\sigma$' corresponds to a feedback mode where the sub-grid parameters were calibrated at $+2\sigma$ away from the fiducial `L1\_m9' case. Furthermore, the different feedback modes implemented varied the AGN feedback mechanism between thermal and jet feedback. The models listed as `Jet' and `Jet\_fgas$-4\sigma$' use the kinetic, jet-like AGN feedback while the rest default to the thermal implementation \citep{Schaye2023}. All the simulation runs used in this work are summarised in Table \ref{table:sim_details}. We limit this work to runs at redshift 0, since the redshift evolution of the void-galaxy alignment signal in gravity-only simulations has already been studied by \citet{Vielzeuf2026}, and differences due to hydrodynamics would be negligible.

\begin{table}
\caption{Simulation details of the feedback variations used in this work.}
\label{table:sim_details}
\centering
\begin{tabular}{ccccrS[table-format=3.2]} 
\hline
\noalign{\smallskip}
Identifier & $\Delta m_*$ & $\Delta f_{\mathrm{gas}}$ & AGN & $N_\mathrm{b}$ \\
 & ($\sigma$) & ($\sigma$) &  &  \\
 \noalign{\smallskip}
  \hline
  
  L1\_m9 & 0 & 0 & thermal & $1800^3$ \\
  fgas+2$\sigma$ & 0 & +2 & thermal & $1800^3$ \\
  fgas-2$\sigma$ & 0 & -2 & thermal & $1800^3$ \\
  fgas-4$\sigma$ & 0 & -4 & thermal & $1800^3$ \\
  fgas-8$\sigma$ & 0 & -8 & thermal & $1800^3$ \\
  M*-$\sigma$ & -1 & 0 & thermal & $1800^3$  \\
  Jet & 0 & 0 & jets & $1800^3$ \\
  Jet\_fgas-4$\sigma$ & 0 & -4 & jets & $1800^3$ \\
  L2p8\_m9 & 0 & 0 & thermal & $5040^3$ \\
  \hline
\end{tabular}
\tablefoot{All runs have a mean CDM particle mass $\mathrm{m}_{\mathrm{CDM}} = 5.65 \times 10^9\mathrm{M}_{\odot}$. The L2p8\_m9 run has a box size of 2.8 Gpc while the rest have a box size of 1 Gpc. Identifier refers to the simulation run, $\Delta m_*$ is the number of standard deviations by which the observed stellar masses are shifted before calibration, $\Delta f_{\mathrm{gas}}$ is the number of standard deviations the observed cluster gas fractions are shifted before calibration, AGN is the form of AGN feedback implemented and $N_\mathrm{b}$ is the number of baryonic particles.}
\end{table}

\begin{figure}
    \centering
    \includegraphics[scale=0.55]{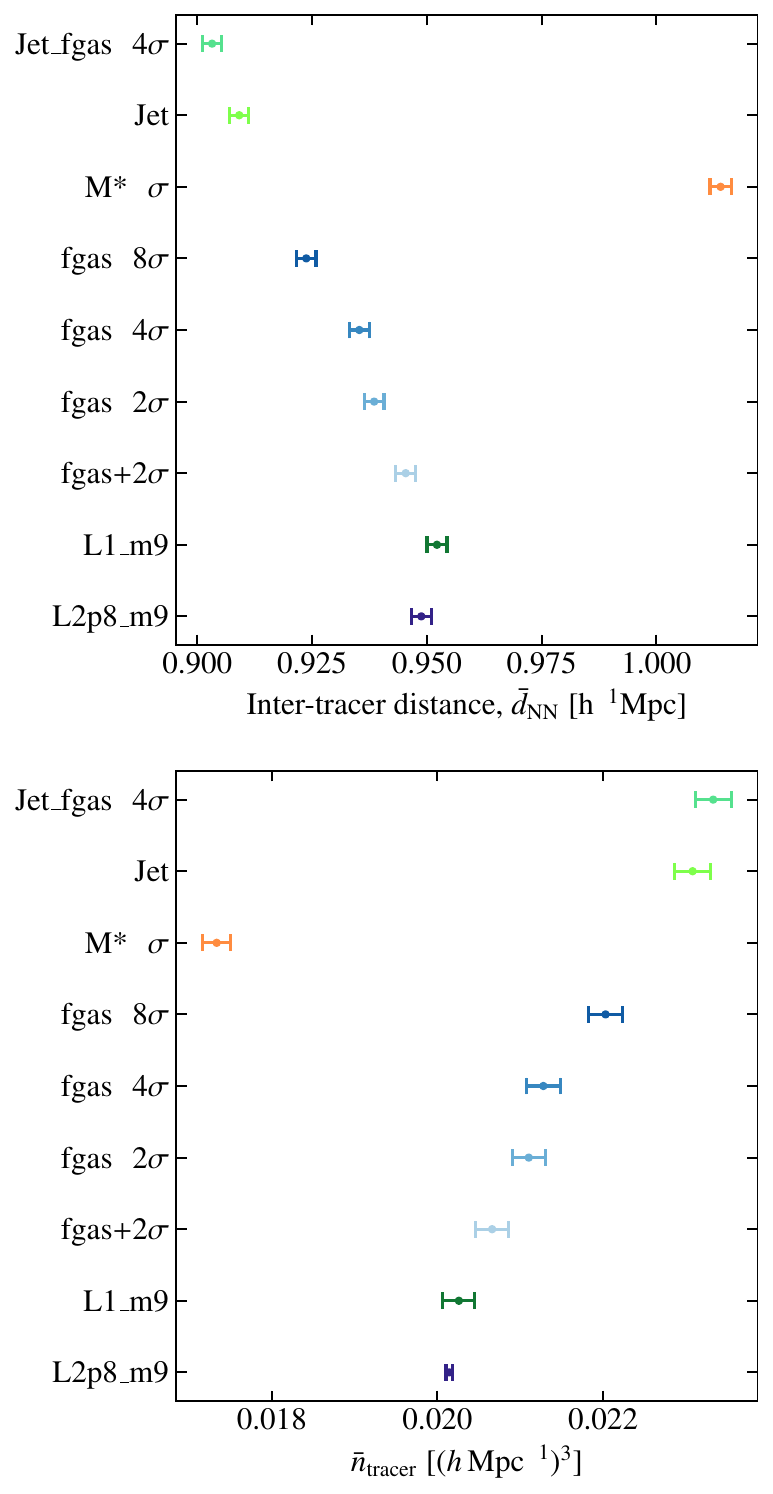}
    \caption{Top: The mean distance between tracer galaxies for the fiducial 2.8 Gpc box and the feedback variations with 1 Gpc box-size. Bottom: the corresponding mean density of tracer galaxies. Stronger feedback expels more material from galaxies, thereby reducing the number of tracers that survive the mass cut. These differences propagate to the inter-tracer distances, which then results in different void-size distributions. The fiducial feedback runs at different box-sizes are consistent with each other. }
    \label{fig:tracer_statistics}
\end{figure}

A 3D Friends-of-Friends (FoF) algorithm with linking length $l = 0.2$ times the mean CDM interparticle separation was first applied to group particles using only the dark matter particles. Gas and stellar particles are then attached to the nearest CDM particle. \pkg{HBT-HERONS} \citep[Hierarchical Bound Tracing - Hydro-Enabled Retrieval of Objects in Numerical Simulations, ][]{Moreno2025}, which is a modified version of HBT+ \citep{Han2018}, then tracks haloes across timesteps to produce a subhalo catalogue. It has been shown to perform better than other subhalo finders \citep{Moreno2025}, and has a number of advantages over other structure-finding algorithms \citep{Chandro-Gomez2025}. Specifically, it is better at tracking objects across snapshots, especially satellites, and has lower miscentering errors. We further used catalogues of simulation quantities calculated by Spherical Overdensity and Aperture Processor (SOAP) \citep{McGibbon2025}.

\subsection{Inertia tensors and shapes}

To estimate the shape of a given galaxy in the simulation, we calculated the inertia tensor using its stellar particles. Galaxies were modelled as 3D ellipsoids whose axes point in the direction of the eigenvectors of the simple inertia tensor (SIT) defined as:

\begin{equation}
\label{eqn:sit}
    I_{ij} = \frac{1}{M}\sum_n m_{(n)}x_{i}^{(n)}x_{j}^{(n)},
\end{equation}

where $i, j = {1, 2, 3}$ correspond to the three axes of the simulation box, $m_n$ is the mass of the $n$th particle, $x_{i, j}^{(n)}$ are the positions of the $n$th particle in the $i$ or $j$ direction and $M$ is the total stellar mass of the object. These were calculated for all bound particles within the half-mass radius of the objects using SOAP \citep{McGibbon2025}. We use the simple iterative tensor scheme, where there is no radial weighting of particles, and the shapes are calculated while iterating over the shape of the bounding ellipsoid. The choice of inertia tensor changes only the amplitude of the measured signal, and we refer the reader to appendix A of \citet{Herle2026a} for a detailed comparison of how the choice of inertia tensor scheme affects results. Thus, our choice of the simple iterative tensor scheme over the reduced and non-iterative variations is motivated by the fact that it produces the strongest alignment amplitude and therefore has the highest signal-to-noise ratio for alignment studies. 

The eigenvalues of the inertia tensor in Eqn. \ref{eqn:sit} are denoted $\lambda_i$, where $i = {1, 2, 3}$ correspond to the three axes of the ellipsoid. The lengths of the three axes of this ellipsoid, the major, intermediate and minor axes, are given by $a = \sqrt{\lambda_1}$, $b = \sqrt{\lambda_2}$ and $c = \sqrt{\lambda_3}$ respectively. Projected shapes are obtained by summing over only $i, j = 1,2$ in Eqn. \ref{eqn:sit}. We further define the axis ratio $q = b/a$. The eigenvectors of the inertia tensor, $\hat{e}_i$, encode the orientation of the object. 

\section{Formalism}
\label{sect:formalism}

The theoretical formalism used in this work closely follows that developed in previous works \citep{dAssignies2022, Vielzeuf2026}, and we summarise it here for completeness. For the full derivation, we refer the reader to sections 3.2 - 3.3 of \citet{Vielzeuf2026}.

In the IA literature, the linear alignment \citep[LA, ][]{Catelan2001} model has largely been replaced by models that capture more non-linear physics, like the Non-Linear Alignment \citep[NLA, ][]{Hirata2004, Bridle2007} or the Tidal Alignment and Tidal Torquing \citep[TATT, ][]{Blazek2019} models. For the case of void-galaxy alignments, however, we are well in the linear regime, and can make use of LA. Within LA theory, the intrinsic alignment shear field, $\gamma^{\mathrm{I}}$, depends linearly on the gravitational potential, and can be expressed in Fourier space as:

\begin{align}
\label{eqn:gamma_1}
\gamma_1^{\mathrm{I}}(\mathbf{k}) = \frac{A_1 C_1}{4\pi G_{\mathrm{N}}}(k^2_x- k^2_y) \psi\mathbf{(k)},
\end{align}

\begin{align}
\label{eqn:gamma_2}
\gamma_2^{\mathrm{I}}(\mathbf{k}) = \frac{A_1 C_1}{2\pi G_{\mathrm{N}}}(k_xk_y) \psi\mathbf{(k)},
\end{align}

where ${C_1} = 5 \times 10^{-14} \mathrm{M}_{\odot}^{-1}h^{-2} \mathrm{Mpc^3}$ is a normalisation constant set by \citet{Brown2002} for low-redshift IA measurements in SuperCOSMOS \citep{Hambly2001}, $\psi\mathbf{(k)}$ is the gravitational potential in Fourier space, $\mathbf{k} = (k_x, k_y, k_z)$ is the 3-D wavenumber and $k^2 = k_x^2 + k_y^2+k_z^2$. 

The gravitational potential can be related to the matter density contrast, $\delta_{\mathrm{m}}\mathbf({k})$ using:

\begin{align}
\label{eqn:potential}
    \psi(\mathbf{k}) = - \frac{4 \pi G_{\mathrm{N}} \bar{\rho}_{\mathrm{m},0}\delta_{\mathrm{m}}(k)}{D(z)k^2},
\end{align}

where $\bar{\rho}_{\mathrm{m},0}$ is the present-day mean matter density, and $D(z)$ is the linear growth factor normalised to be equal to 1 at $z = 0$. Substituting $\psi(\mathbf{k})$ from Eqn. \ref{eqn:potential} into Eqns. \ref{eqn:gamma_1} and \ref{eqn:gamma_2}, we arrive at:

\begin{align}
\label{eqn:gamma_1prime}
\gamma_1^\mathrm{I}(\mathbf{k}) = - A_1C_1\frac{k^2_x- k^2_y}{k^2}\frac{\bar{\rho}_{\mathrm{m},0}}{D(z)}\delta_{\mathrm{m}}(k),
\end{align}
and
\begin{align}
\label{eqn:gamma_2prime}
\gamma_2^\mathrm{I}(\mathbf{k}) = - A_1C_1\frac{2k_xk_y}{k^2}\frac{\bar{\rho}_{\mathrm{m},0}}{D(z)}\delta_{\mathrm{m}}(k).
\end{align}

The 2-point correlation function in real space between the void positions $\delta_{\mathrm{v}}(r)$ and the galaxy shape field derived above can be expressed using an inverse Fourier transform as

\begin{align}
   \xi_{\mathrm{v},1}^\mathrm{I}(\mathbf{r})
    &= \left\langle
        \delta_{\mathrm{v}}(\mathbf{r^\prime})
        \gamma^\mathrm{I}_{1/2}(\mathbf{r^\prime+r})
       \right\rangle \\
    &= \int \frac{\mathrm{d}^3 k}{(2\pi)^3}\frac{\mathrm{d}^3 k^\prime}{(2\pi)^3}
       e^{i\mathbf{k^\prime}\cdot\mathbf{r}}
       \left\langle
        \delta_{\mathrm{v}}^*(\mathbf{k})
        \gamma^\mathrm{I}_{1/2}(\mathbf{k^\prime})
       \right\rangle .
\end{align}

Inserting Eqns. \ref{eqn:gamma_1prime} and \ref{eqn:gamma_2prime}, we arrive at

\begin{align}
    \xi_{\mathrm{v},1}^\mathrm{I}(\mathbf{r})
    &= - A_1 C_1
       \frac{\bar{\rho}_{\mathrm{m},0}}{D(z)}
       \int \frac{\mathrm{d}^3 k}{(2\pi)^3}
       \frac{\mathrm{d}^3 k^\prime}{(2\pi)^3}
    \notag\\
    &\hspace{6em}\times
       e^{i\mathbf{k^\prime}\cdot\mathbf{r}}
       \frac{k_x^{\prime 2}-k_y^{\prime 2}}{k^{\prime 2}}
       \left\langle
           \delta_{\mathrm{v}}^*(\mathbf{k})
           \delta_{\mathrm{m}}(\mathbf{k^\prime})
       \right\rangle ,
       \\
    \xi_{\mathrm{v},2}^\mathrm{I}(\mathbf{r})
    &= - A_1 C_1
       \frac{\bar{\rho}_{\mathrm{m},0}}{D(z)}
       \int \frac{\mathrm{d}^3 k}{(2\pi)^3}
       \frac{\mathrm{d}^3 k^\prime}{(2\pi)^3}
       \notag\\
    &\hspace{6em}\times
       e^{i\mathbf{k^\prime}\cdot\mathbf{r}}
       \frac{2k_x^{\prime 2} k_y^{\prime 2}}{k^{\prime 2}}
       \left\langle
           \delta_{\mathrm{v}}^*(\mathbf{k})
           \delta_{\mathrm{m}}(\mathbf{k^\prime})
       \right\rangle .
\end{align}

With statistical homogeneity and isotropy, the cross-power spectrum can be defined as 

\begin{equation}
    \left\langle\delta_{\mathrm{v}}^*(\mathbf{k}) \delta_{\mathrm{m}}(\mathbf{k^\prime})\right\rangle = (2\pi)^3 \delta_{\mathrm{D}}^3 (\mathbf{k} - \mathbf{k}')P_{\mathrm{vm}}(k).
\end{equation}

Since observationally, we are limited to projected separations only, we further decompose the separation vector $r$ into the projected separation $r_{\mathrm{p}}$ and a line-of-sight component $\Pi$. We can express this as \citep[see][for details]{Vielzeuf2026}: 

\begin{align}
    \xi_{\mathrm{v}+}(r_{\mathrm{p}},\Pi)
    &= A_1 C_1
       \frac{\bar{\rho}_{\mathrm{m},0}}{2\pi^2 D(z)}
       \int_0^\infty \mathrm{d}k_\perp
       \int_0^\infty \mathrm{d}k_z
       \notag\\
    &\quad\times
       \frac{k_\perp^3}
            {k_\perp^2+k_z^2}
       P_{\mathrm{vm}}
       \left(\sqrt{k_\perp^2+k_z^2}\right)
       J_2(k_\perp r_{\mathrm{p}})
       \cos(k_z\Pi).
\end{align}

Integrating the 3-dimensional $\xi_{\mathrm{v}+}(r_{\mathrm{p}},\Pi)$ along the line-of-sight, the projected correlation function is obtained:

\begin{align}
    w_{\mathrm{v}+}^\mathrm{I} (r_{\mathrm{p}}) = \int^{\Pi_{\mathrm{max}}}_{-\Pi_{\mathrm{max}}} \xi_{\mathrm{v}+}(r_{\mathrm{p}},\Pi) \mathrm{d}\Pi
\end{align}

The projected void-galaxy alignment signal exhibits two distinct regimes, reflecting the different environments in which galaxies reside relative to the void centre. Following \citet{dAssignies2022} and \citet{Vielzeuf2026}, we distinguish between (i) the intermediate-scale regime (ISR), which probes galaxies near and inside the void radius, and (ii) the large-scale regime (LSR), which probes galaxies well outside the void. Galaxies within the ISR align radially toward the matter overdensities surrounding the void, which corresponds to tangential alignment with respect to the void centre itself, resulting in a negative signal. Galaxies in the LSR, however, are well outside the void radius, and thus feel the tidal field of the overdensities around the void (i.e. the compensation wall) and are therefore radially aligned with the voids. The larger the void radius, the weaker this part of the signal is.

In the ISR, the signal can be modelled in analogy to the $w_{\mathrm{g}+}$ case in the galaxy alignment literature, but exploiting the fact that the void-matter correlation function $\xi_{\mathrm{vm}}$ is equivalent to the void-matter density profile, $\Delta_{\mathrm{v}}$. Thus, using $\Delta_{\mathrm{v}}(k) \equiv P_{\mathrm{vm}}(k)$ and integrating over $\Pi$, we arrive at

\begin{align}
    w^\mathrm{I}_{\mathrm{v}+} = A_{\mathrm{v}} \frac{C_1\rho_{\mathrm{crit}}\Omega_{\mathrm{m}}}{\pi^2} &\int^{+\infty}_0 \mathrm{d}z \frac{W(z)}{D(z)}  \int^{+\infty}_0 \mathrm{d}k_{\perp} \int^{+\infty}_0 \mathrm{d}k_{z} \notag\\
    &\times \frac{k^3_{\perp}}{k^2k_z}\Delta_{\mathrm{v}}(k)\sin(k_z \Pi_{\mathrm{max}})J_2(k_{\perp}r_{\mathrm{p}}).
\end{align}

Since we will work only with simulation snapshots, the void-galaxy window function $W(z) =$ 1, and we get

\begin{align}
\label{eqn:isr_term}
    w^\mathrm{I}_{\mathrm{v}+} = A_{\mathrm{v}} \frac{C_1\rho_{\mathrm{crit}}\Omega_{\mathrm{m}}}{\pi^2 D(z)} &  \int^{+\infty}_0 \mathrm{d}k_{\perp} \int^{+\infty}_0 \mathrm{d}k_{z} \notag\\
    &\times \frac{k^3_{\perp}}{k^2k_z}\Delta_{\mathrm{v}}(k)\sin(k_z \Pi_{\mathrm{max}})J_2(k_{\perp}r_{\mathrm{p}}).
\end{align}

In the LSR, voids trace the underlying matter distribution, and thus can be treated as biased tracers of the matter field. The LSR term therefore picks up a dependence on the large-scale linear void bias $b_{\mathrm{v}}(R_{\mathrm{v}})$. Moreover, the void-matter power spectrum can be expressed in terms of the linear-matter power spectrum, $P_{\mathrm{vm}}(k) = b_{\mathrm{v}}(R_{\mathrm{v}}) P_{\mathrm{mm}}^{\mathrm{lin}}(k)$. The projected correlation function in the LSR is then:

\begin{align}
    w^\mathrm{I}_{\mathrm{v}+} = A_{\mathrm{v}} b_{\mathrm{v}} (R_{\mathrm{v}}) \frac{C_1\rho_{\mathrm{crit}}\Omega_{\mathrm{m}}}{\pi^2D(z)} &  \int^{+\infty}_0 \mathrm{d}k_{\perp} \int^{+\infty}_0 \mathrm{d}k_{z} \notag\\
    &\times \frac{k^3_{\perp}}{k^2k_z} P_{\mathrm{mm}}^{\mathrm{lin}}
    (k)\sin(k_z \Pi_{\mathrm{max}})J_2(k_{\perp}r_{\mathrm{p}}).
\end{align}

We therefore model the projected void-galaxy alignment signal as the sum of the ISR and LSR contributions. Both regimes share a common alignment amplitude, $A_{\mathrm{v}}$, while the LSR also depends on $b_{\mathrm{v}}$, which is a function of void radius. Joint fitting of these two regimes with a single measurement of $w^\mathrm{I}_{\mathrm{v}+}$ constrains the alignment amplitude and void bias simultaneously. We describe the estimators used to measure the correlation functions and the procedure adopted to fit the model below.

\subsection{Estimators}
In order to calculate the position-shape (`V+') correlation functions that we use in this work, we employ the generalised Landy-Szalay correlation function estimators \citep{Landy1993}, which are defined as:

\begin{equation}
\label{eqn:xi_gg}
    \xi_{\mathrm{pp}} = \frac{SD - R_SD - SR_D+R_SR_D}{R_S R_D},
\end{equation}

\begin{equation}
    \xi_{\mathrm{p}+} = \frac{S_+D - S_+R_D}{R_S R_D},
\end{equation}

\noindent where $S$ is the shape sample and $D$ is the position sample. $R_S$ and $R_D$ are the shape and position random samples, respectively. In the above equations, `p' denotes the position sample (which represents galaxy, void or matter particle positions). For all $w^\mathrm{I}_{\mathrm{v+}}$ measurements in this work, we employ a random catalogue that is ten times larger than the dataset. We verified convergence by comparing with a catalogue twenty times larger and found that the increase does not change our results. The terms containing shears are calculated using

\begin{equation}
    S_+X = \sum_{i\in S, j\in X} \gamma_+^{(i)}\langle j | i \rangle.
\end{equation}
\noindent where $X$ is either $D$ or $R_D$, $\gamma_+$ measures the components of the ellipticity along the line joining the pair of galaxies, and  $\langle j | i \rangle$ indicates galaxy shape $i$ with respect to separation vector towards galaxy $j$.

All correlation functions presented in this work were computed using \pkg{IACorr},\footnote{https://github.com/elizabethjg/IACorr} which is built upon \pkg{TreeCorr} \citep{Jarvis2004}. We used the delete-one jack-knife (JK) method to estimate covariance matrices \citep[for more details, see][]{Norberg2009}. The covariance matrix is given by

\begin{equation}
\mathrm{Cov}_{\mathrm{JK}} =
\frac{N_{\mathrm{JK}}-1}{N_{\mathrm{JK}}}
\sum_{i=1}^{N_{\mathrm{JK}}}
\bigl(
\mathbf{w}_{\mathrm{ab},i}-\bar{\mathbf{w}}_{\mathrm{ab}}
\bigr)
\bigl(
\mathbf{w}_{\mathrm{ab},i}-\bar{\mathbf{w}}_{\mathrm{ab}}
\bigr)^{\mathrm{T}},
\end{equation}

\noindent where $N_{\mathrm{JK}}$ is the number of jack-knife patches, $\mathbf{w}_{\mathrm{ab},i}$ is the correlation function after removing the signal of the $i$th JK region and $\bar{\mathbf{w}}_{\mathrm{ab}}$ is the mean of all the JK regions. We use $N_{\mathrm{JK}} = 64$ as the default number of patches in this work.

We model the signal in the ISR and LSR jointly, thereby constraining the void-galaxy alignment amplitude $A_{\mathrm{v}}$ and the void bias $b_{\mathrm{v}}$. Since $b_{\mathrm{v}}$ is technically a function of void radius, we must model the signal in bins of $R_{\mathrm{v}}$ that are small enough that $b_{\mathrm{v}}$ is a constant within the bin. The projected correlation function $w^\mathrm{I}_{\mathrm{v+}}$ is a combination of the ISR and LSR contributions, and we model each in the following ranges, taken from \citet{Vielzeuf2026}:

\begin{enumerate}
    \item ISR: 6 $h^{-1}$Mpc $< r_{\mathrm{p}} < $ 2.5 $R_{\mathrm{v}}$; 
    \item LSR: 4 $R_{\mathrm{v}}$ $< r_{\mathrm{p}} < $ 500 $h^{-1}$Mpc.
\end{enumerate}

In the above ranges, $R_{\mathrm{v}}$ denotes some characteristic void radius for each bin. We tested our results using both the mean and median radius in each bin, and found that the difference is negligible. We use the mean radius in each bin for all the results presented in this work as it is commonly used in the literature since it can be derived via void-profile stacking. 

To model our data vectors, we used \pkg{IATheory}\footnote{https://github.com/DavidNavarroG/IATheory} \citep{Navarro-Girones2026, Herle2026a} and \pkg{GNAT} (van Heukelum et al. 2026, in prep.), and we used the {\tt nautilus} sampler \citep{nautilus} to sample our parameter space.

\section{Data}
\label{sect:data}

\subsection{Void catalogue}

\begin{figure}
    \centering
    \includegraphics[width=\columnwidth]{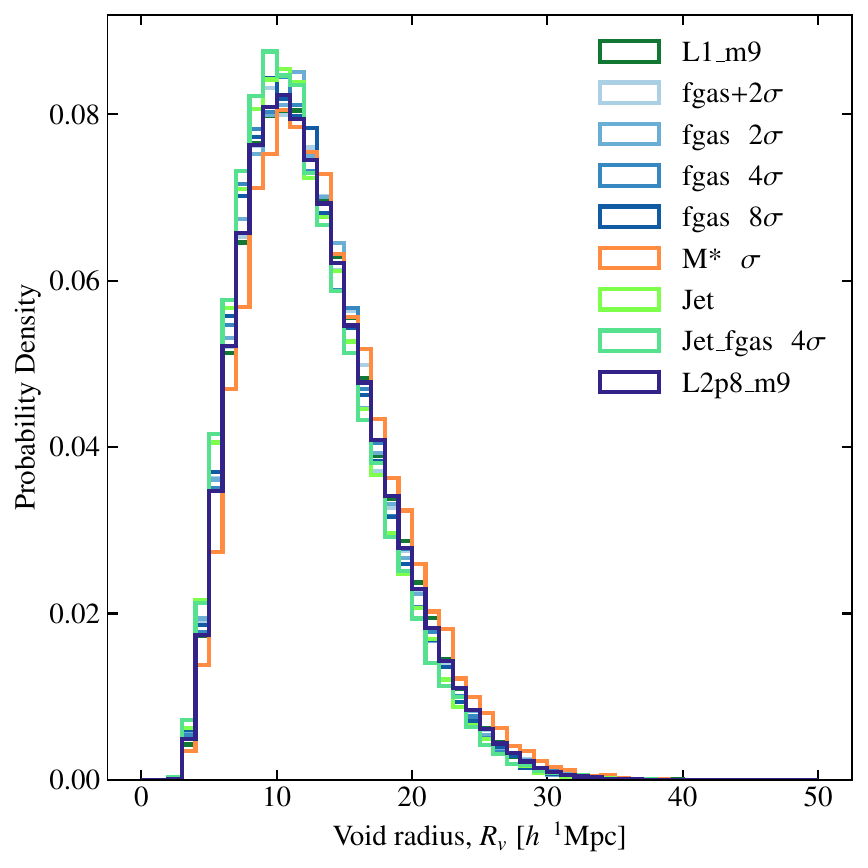}
    \caption{The distribution of radii, $R_v$, for the void sample used in this work. The fiducial 2.8 Gpc box sample as well as the feedback variation samples from the 1 Gpc boxes are shown.}
    \label{fig:Rv_distribution}
\end{figure}

\begin{figure}
    \centering
    \includegraphics[scale=0.55]{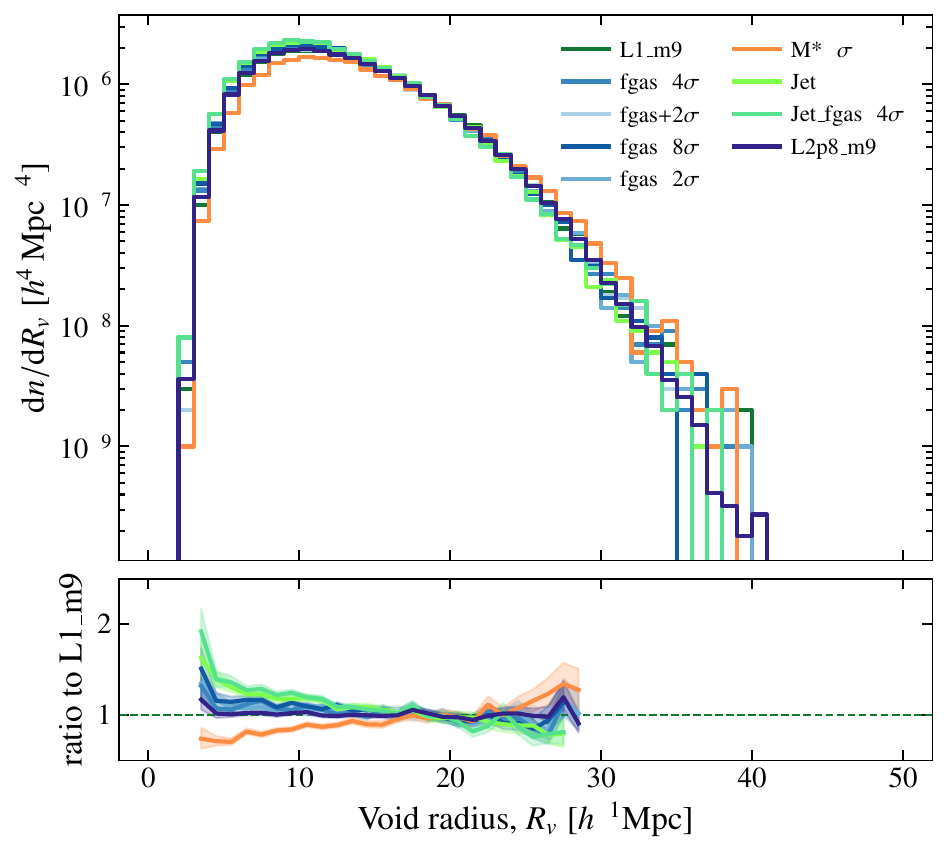}
    \caption{The normalised void size function for voids used in this work, for the 2.8 Gpc box at fiducial feedback and all feedback variations at 1 Gpc. The bottom panel shows the ratio of each with the fiducial 1 Gpc run. The errors on the ratio are obtained by bootstrapping. Stronger feedback results in fewer small voids compared to the fiducial.}
    \label{fig:void_size_function}
\end{figure}

\begin{table*}
\caption{Number of voids, mean and median void radius per radius bin for the 1\,Gpc FLAMINGO feedback variations.}
\label{table:void_stats_1gpc}
\centering
\begin{tabular}{l
                r S[table-format=2.2] S[table-format=2.2]
                r S[table-format=2.2] S[table-format=2.2]
                r S[table-format=2.2] S[table-format=2.2]}
\hline
\noalign{\smallskip}
Identifier
    & \multicolumn{3}{c}{$R^{\mathrm{min}}_v \leq R_v < 10$}
    & \multicolumn{3}{c}{$10 \leq R_v < 20$}
    & \multicolumn{3}{c}{$20 \leq R_v < 30$} \\
    & {$N_\mathrm{voids}$} & {$\langle R_v \rangle$} & {$\tilde{R}_v$}
    & {$N_\mathrm{voids}$} & {$\langle R_v \rangle$} & {$\tilde{R}_v$}
    & {$N_\mathrm{voids}$} & {$\langle R_v \rangle$} & {$\tilde{R}_v$} \\
    & & {[$h^{-1}$ Mpc]} & {[$h^{-1}$ Mpc]}
    & & {[$h^{-1}$ Mpc]} & {[$h^{-1}$ Mpc]}
    & & {[$h^{-1}$ Mpc]} & {[$h^{-1}$ Mpc]} \\
\noalign{\smallskip}
\hline
\noalign{\smallskip}
L1\_m9              &  7\,731 &  7.65 &  7.88 & 13\,511 & 14.08 & 13.72 & 2\,213 & 22.84 & 22.21 \\
fgas$+2\sigma$      &  8\,140 &  7.64 &  7.85 & 13\,760 & 14.07 & 13.72 & 2\,153 & 22.89 & 22.29 \\
fgas$-2\sigma$      &  8\,251 &  7.60 &  7.79 & 14\,048 & 14.02 & 13.65 & 2\,123 & 22.88 & 22.26 \\
fgas$-4\sigma$      &  8\,468 &  7.64 &  7.82 & 14\,038 & 14.04 & 13.66 & 2\,092 & 22.80 & 22.27 \\
fgas$-8\sigma$      &  8\,832 &  7.62 &  7.82 & 14\,326 & 14.01 & 13.62 & 2\,066 & 22.79 & 22.20 \\
M$^{*}-\sigma$         &  6\,194 &  7.74 &  7.98 & 12\,390 & 14.18 & 13.82 & 2\,326 & 23.10 & 22.50 \\
Jets                &  9\,487 &  7.57 &  7.77 & 14\,680 & 13.93 & 13.55 & 2\,039 & 22.70 & 22.09 \\
Jets fgas$-4\sigma$ &  9\,908 &  7.58 &  7.79 & 14\,779 & 13.94 & 13.53 & 1\,953 & 22.78 & 22.22 \\
\noalign{\smallskip}
\hline
\end{tabular}
\tablefoot{$\langle R_v \rangle$ denotes the mean and $\tilde{R}_v$ the median void radius within each bin. A minimum radius cut of $R_v > 2.5\,\bar{d}_\mathrm{NN}$ is applied prior to binning, where $\bar{d}_\mathrm{NN}$ is the mean nearest-neighbour tracer separation.}
\end{table*}

\begin{table}
\caption{Number of voids, mean and median void radius per radius bin for the L2p8\_m9 (2.8\,Gpc) \pkg{FLAMINGO} simulation.}
\label{table:void_stats_2p8gpc}
\centering
\begin{tabular}{c r S[table-format=2.2] S[table-format=2.2]}
\hline
\noalign{\smallskip}
$R_v$ bin [$h^{-1}$ Mpc] & $N_\mathrm{voids}$
  & {$\langle R_v \rangle$ [$h^{-1}$ Mpc]}
  & {$\tilde{R}_v$ [$h^{-1}$ Mpc]} \\
\noalign{\smallskip}
\hline
\noalign{\smallskip}
$R^{\mathrm{min}}_v$--$10$  & 173\,011 &  7.65 &  7.87 \\
$10$--$15$ & 191\,370 & 12.36 & 12.29 \\
$15$--$20$ & 106\,791 & 17.16 & 17.01 \\
$20$--$25$ &  38\,974 & 22.00 & 21.78 \\
$25$--$30$ &   9\,062 & 26.81 & 26.56 \\
$30$--$50$ &   1\,378 & 32.07 & 31.55 \\
\noalign{\smallskip}
\hline
\end{tabular}
\tablefoot{Finer bins are used here relative to the 1\,Gpc simulations (Table~\ref{table:void_stats_1gpc}) because the larger volume yields sufficient statistics to resolve substructure in the size function at $R_v > 20$ \,$h^{-1}$ Mpc. $\langle R_v \rangle$ denotes the mean and $\tilde{R}_v$ the median void radius.}
\end{table}

Starting from the halo and galaxy catalogue from \pkg{HBT-HERONS} \citep{Moreno2025}, we used the galaxies as tracers of the matter field in order to find voids. This choice was motivated by the fact that observations are limited to using galaxies as tracer particles for void finding. We selected galaxies that have a stellar mass more than $10^{10} \ \mathrm{M}_{\odot}$. Note that since we only use the positions of these galaxies, we can set a lower stellar mass threshold than for the galaxy shape sample. The density of the tracer sample sets the minimum size of the voids we can reliably identify in the simulation, and the average distance between galaxies, called the inter-tracer separation, can thus be used to remove spurious voids from our sample. 

We used the \pkg{ZOBOV} algorithm \citep{Neyrinck2008}, which is based on the Watershed Void Finder \citep{Platen2007}, to identify voids in the \pkg{FLAMINGO} runs. \pkg{ZOBOV} is implemented using the publicly available code \pkg{REVOLVER} \citep{Nadathur2019}. No assumptions were made about the shape or symmetry of voids. The radius is defined by summing the Voronoi cell volumes found within \pkg{REVOLVER}, and taking the radius corresponding to a sphere of equal volume. Given the fundamental differences between void finders, it is expected that our void sample and the derived correlations will depend on this choice. In this work, we have confined our void catalogue to that found by \pkg{ZOBOV}, since it has been used widely in the literature \citep[see][for recent examples]{Song2026, Papini2026}. Thus, our results can be used to interpret observational results given that similar void definitions and void-finding algorithms are used. We leave a comparison of the effect of void finder on our inferred alignment amplitudes to future work. 

We ensure that there are no voids in our sample with a void radius less than 2.5 times the inter-tracer separation, which corresponds to 2.37 $h^{-1}$Mpc \citep{Contarini2026}. The strength of baryonic feedback strongly impacts the masses of galaxies, and since we need to apply a stellar mass cut to make the tracer catalogue, our catalogues consequently depend on the feedback model adopted. Given that the tracer density determines the minimum void radius that can be reliably identified, differences in the tracer population can propagate into the resulting void-size function. We therefore investigate how the feedback-dependent tracer densities affect the void populations identified in each simulation. This is illustrated in Fig. \ref{fig:tracer_statistics}, which shows the distance between galaxies (tracers) used for void-finding on the top panel, and the resulting tracer density on the bottom panel. This is shown for each of the feedback modes. We can clearly see a feedback dependence here, which then leads to differences in the inter-tracer distance. Stronger feedback expels more mass from galaxies, naturally reducing the number of galaxies that survive the mass cut. This then impacts the tracer density and thus the inter-particle distance.

The normalised distribution of void radii, $R_{\mathrm{v}}$, is shown in Fig. \ref{fig:Rv_distribution} for all feedback variations. The 2.8 Gpc box at fiducial feedback is shown in dark blue. $R_{\mathrm{v}}$ ranges from $\sim2.5-41$ $h^{-1}$Mpc, with a peak at around 15 $h^{-1}$Mpc. All the feedback variations of the 1 Gpc box are also shown. The volume-normalised void-size function is shown in Fig. \ref{fig:void_size_function}, for both the baseline 2.8 Gpc box, and the feedback variations of the 1 Gpc box. The bottom panel shows the ratio of the size-function of all the runs with the fiducial 1 Gpc run. We also see differences between the feedback modes, with the `M*-$\sigma$' variation showing the strongest suppression of small voids compared to the fiducial feedback variation. This can be attributed to the stronger feedback smoothing small-scale density fluctuations and thus reducing the abundance of small voids \citep{Ferlito2026}. 

Table \ref{table:void_stats_1gpc} shows the number of voids, $N_{\mathrm{v}}$ in each $R_{\mathrm{v}}$ bin, as well as the mean and median $R_{\mathrm{v}}$ for each bin for each of the feedback variations of the 1 Gpc box. Given the larger size of the 2.8 Gpc box, we can further divide our sample into more $R_{\mathrm{v}}$ bins. These statistics are also shown for the 2.8 Gpc box in Table \ref{table:void_stats_2p8gpc}. Having constructed the void catalogues, we next define the galaxy sample used to measure the void-galaxy alignment signal.

\subsection{Galaxy sample}

Our galaxy sample consists of galaxies that have more than 300 stellar particles, ensuring a well-resolved shape, and whose haloes have a bound dark matter mass greater than $10^{12} \ \mathrm{M}_{\odot}$. These cuts ensure that both the dark matter and stellar shapes we use in this work are unbiased; they have also been used extensively in the literature \citep{Chisari2015, Chisari2015b, Velliscig2015a, Herle2025, Herle2026a}. We further select only central galaxies, as these tend to dominate the alignment signal.

Given the resolution of \pkg{FLAMINGO}, the stellar and dark matter particle cuts ensured that the resulting sample corresponds to a Luminous Red Galaxy (LRG) sample \citep[see Appendix A of][for disc fractions]{Herle2026b}. In total we have 177,977 galaxies for the fiducial 1 Gpc run (`L1\_m9') and 3,948,414 for the 2.8 Gpc run (`L2p8\_m9'). This selection therefore provides a sample of predominantly elliptical galaxies, allowing us to investigate the alignment signal of the population most relevant for conventional weak-lensing IA analyses \citep{Navarro-Girones2026}.

\section{Results}
\label{sect:results}

\begin{figure*}
    \centering
    \includegraphics[scale=0.7]{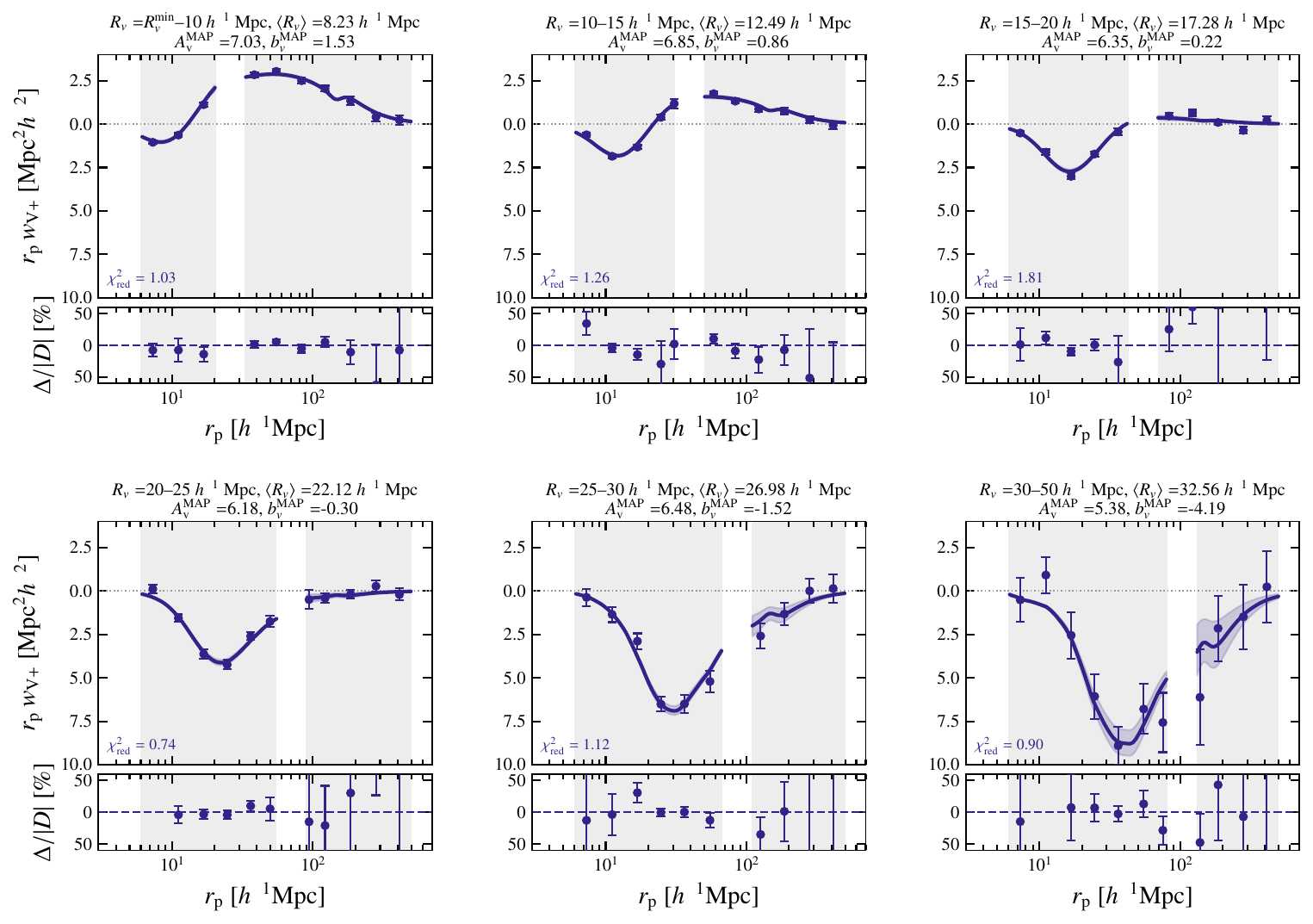}
    \caption{Variation of $w^\mathrm{I}_{\mathrm{v}+}$ with the projected separation, $r_{\mathrm{p}}$ for the void and galaxy sample of the 2.8 Gpc box, for different void radius bins. The best-fitting model is overplotted, with the shaded regions denoting $1\sigma$ model errors. The ISR and LSR regions are marked by the shaded regions, and the residuals between the model and data are shown in the bottom panels of each subfigure.}
    \label{fig:wvp_all}
\end{figure*}

\begin{figure*}
    \centering
    \includegraphics[scale=0.5]{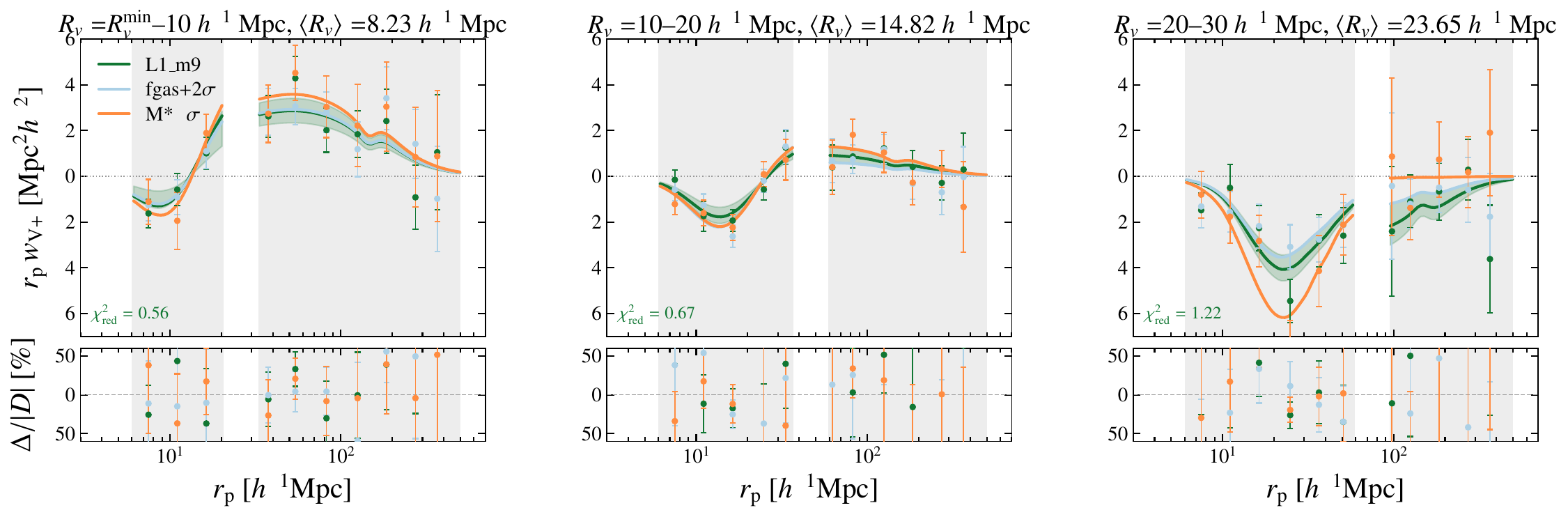}
    \caption{Same as Fig. \ref{fig:wvp_all}, but for the void and galaxy sample of three representative feedback modes of 1 Gpc box-size, for different void radius bins.}
    \label{fig:wvp_all_1gpc}
\end{figure*}

We begin by describing the choices involved in modelling the void-galaxy alignment signal. Firstly, we note that we need to have relatively narrow binning in void radius, in order for the assumption that $b_{\mathrm{v}}$ is constant within that bin to be valid. We split our void sample into three $R_{\mathrm{v}}$ bins for the 1 Gpc box and into six bins for the 2.8 Gpc box, listed in Tables \ref{table:void_stats_1gpc} and \ref{table:void_stats_2p8gpc}.

\begin{figure}

    \includegraphics[width=\columnwidth]{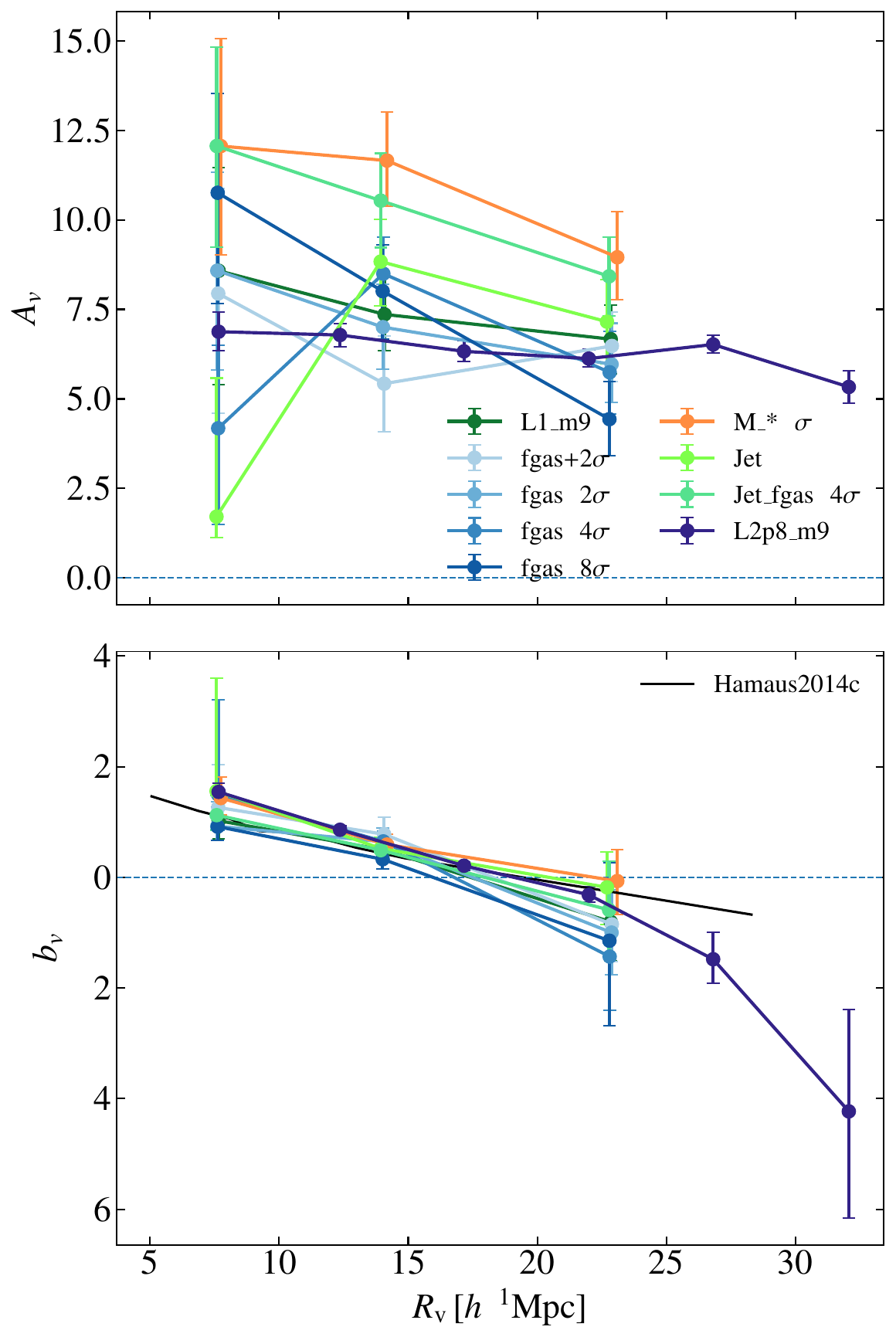}
    \caption{The variation of the galaxy-void alignment amplitude $A_{\mathrm{v}}$ and $b_{\mathrm{v}}$} with the mean void radius, $R_{\mathrm{v}}$. This is shown for the various feedback modes of 1 Gpc box-size, and for the 2.8 Gpc box at fiducial feedback. Also plotted in black for reference is the result from \citet{Hamaus2014c}, which shows that we recover a similar compensation scale as that work.
    \label{fig:av_bv_vs_rv}
\end{figure}

\begin{figure}

    \includegraphics[width=\columnwidth]{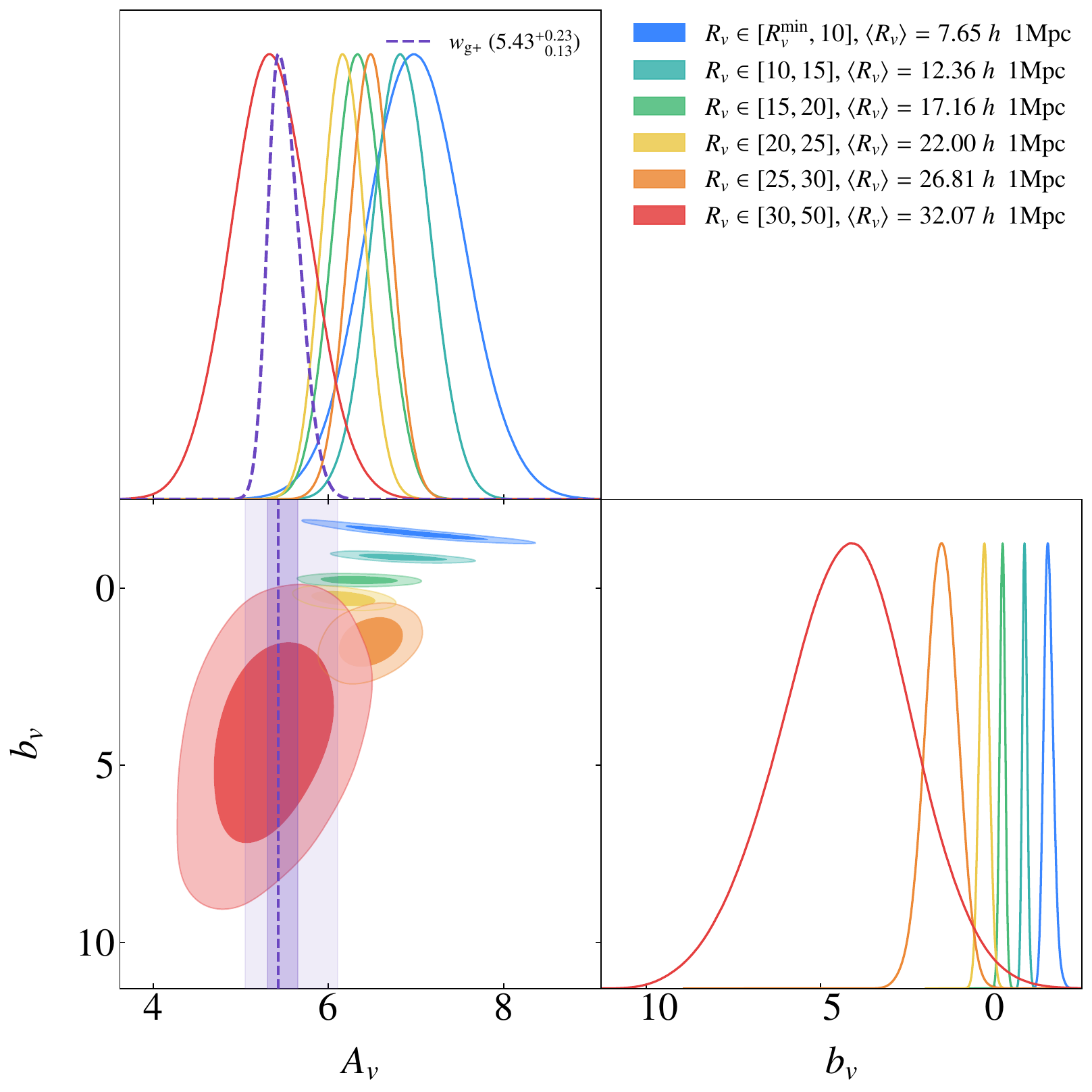}
    \caption{Contour plot comparing the best-fit alignment amplitude for central galaxies from $w_{\mathrm{g}+}$ fit over 30-100 Mpc with $A_\mathrm{v}$ for each $R_\mathrm{v}$ bin. Measuring the amplitude with both methods gives comparable values as expected, since both probe the same galaxy distribution.}
    \label{fig:nla_comp}
\end{figure}

Having defined the void radius bins, we next consider how to estimate the void-matter density profile, $\Delta_{\mathrm{v}}$, which enters directly into the ISR contribution to our model. The cross-correlation between void positions and matter particle positions can be shown to be equivalent to the void-density profile \citep[see][for details]{Peebles1980, Chan2014}. Therefore, $\Delta_{\mathrm{v}}$ can either be computed using the estimator described in Eqn. \ref{eqn:xi_gg} with void and matter positions, or computed by calculating the matter density in concentric spherical shells centred around the void centre. In principle, these should give equivalent profiles, but they differ in practice. This is described in more detail in Appendix \ref{app:modelling_choices}. In the literature \citep[for example]{Chan2014, Contarini2026}, the density shell profile method is usually used, but here we opt for the cross-correlation method. This is because for the modelling setup used in this work, we can consistently capture the cross-covariance between $w^\mathrm{I}_{\mathrm{v+}}$ and $\xi_{\mathrm{vm}}$ using the same jack-knife patching and covariance estimation method. To measure $\xi_{\mathrm{vm}}$, we use the estimator in Eqn. \ref{eqn:xi_gg} for matter particle positions. We downsample the particles in the simulation box and use 1\% of the total particles, and set the random catalogue to be of size 500,000. Even with a small fraction of the total particles, the SNR of the void-profile is much larger than the $w^\mathrm{I}_{\mathrm{v+}}$ we are modelling.

The void-matter profile obtained from the cross-correlation estimator is inherently noisy, and therefore requires smoothing before it can be used to calculate the ISR contribution.  We applied the Savitzky-Golay filter \citep{Savitzky1964} to our void profiles before calculating the ISR term necessary to model $w^\mathrm{I}_{\mathrm{v}+}$. The choice of the window length (the smoothing scale) is important for the quality of the fits, and we discuss how the choice of smoothing length affects our results in Appendix \ref{app:modelling_choices}. To summarise, a window length of 1501 is optimal for preserving features of the signal while not oversmoothing it, resulting in reasonable reduced chi-squared values.

After establishing the modelling procedure and the relevant smoothing scale, we now turn to the measured void-galaxy alignment signal. Fig. \ref{fig:wvp_all} shows the measured projected void-galaxy alignment signal, $w^\mathrm{I}_{\mathrm{v}+}$, as a function of the distance to the void centre for the 2.8 Gpc box along with the best-fit model, for each void radius bin. We see a negative signal in the ISR, as galaxies are anti-aligned with respect to the void, which then transitions into a positive signal when beyond the void radius. The shaded regions show the ISR and LSR, and the bottom panel of each sub-figure shows the residuals between the data and model. We also compare the fiducial feedback variation with two example variations in Fig.\ \ref{fig:wvp_all_1gpc}. We see that the strong supernova mode ($\mathrm{M}^*-\sigma$) has a slightly more pronounced peak and trough compared to the fiducial, which we will later describe when discussing Fig.\ \ref{fig:av_bv_vs_rv}.

As can be seen from both the residuals and the reduced chi-squared values achieved ($\chi_{\mathrm{red}}^2$), we arrive at reasonable model fits to the \pkg{FLAMINGO} sample. Of note is the variation of the LSR term across void radius bins: the signal goes from clearly positive to null, and then undergoes a sign-flip at the largest radii. At some intermediate radius, the LSR term is close to zero. This can be understood in more detail with Fig. \ref{fig:av_bv_vs_rv}, which shows $A_{\mathrm{v}}$ and $b_{\mathrm{v}}$ as functions of $R_v$. The x-axis shows the mean $R_v$ of each bin. In the literature, voids are classified into two broad categories \citep{Sheth2004a}: void-in-voids and void-in-clouds. A void-in-clouds is one that forms within an overdense region of the universe, and as such will have a smaller void radius. On the other hand, a void-in-void forms within an underdense region and has a larger void radius. This means that for larger void radii, we would expect voids to be anti-biased. As such, $b_{\mathrm{v}}$ is higher than unity for small voids, and then transitions to negative values at larger radii. Essentially, large voids are negative tracers of the matter distribution. On the other hand, small voids are predominantly located in the overdense regions of the universe, like sheets and filaments, and thus are positively biased tracers of the matter field \citep{Hamaus2014c}. We overplot the relation between $R_{\mathrm{v}}$ and $b_{\mathrm{v}}$ from \citet{Hamaus2014c} as a reference in black. We see that the transition from positive to negative $b_{\mathrm{v}}$ happens at around the same void radius as in that work, which we take to be a confirmation of the validity of our modelling methodology. \citet{Hamaus2014c} used a gravity-only simulation of 1 $h^{-1}$Gpc, and measured the void bias using the void-matter correlation function. This comparison demonstrates the improvement in constraining $b_{\mathrm{v}}$ at large void radii gained from our larger box. 

The transition of the void bias can be understood in terms of the compensation wall surrounding voids, a well-studied feature of the void-galaxy cross-correlation function \citep{Sheth2004a, Hamaus2014a, Hamaus2014b, Hamaus2014c}. It arises due to the overdensity of tracers surrounding each void. Small voids are thus overcompensated structures, and hence have $b_{\mathrm{v}} > 1$, whereas the opposite is true for large voids. The compensation scale corresponds to the transition between the two regimes, and is unique for a given tracer density \citep{Hamaus2014c}. While the void bias exhibits a strong dependence on void radius, the alignment amplitude shows a much weaker variation. $A_{\mathrm{v}}$ is roughly constant with $R_{\mathrm{v}}$.

Beyond the dependence of the alignment amplitude and void bias on void radius, we further investigate whether these quantities are sensitive to baryonic physics. Fig.\ \ref{fig:av_bv_vs_rv} also shows the variation of $A_{\mathrm{v}}$ and $b_{\mathrm{v}}$ with baryonic feedback. The values of $b_{\mathrm{v}}$ show little variation between feedback modes, whereas the $A_{\mathrm{v}}$ value does show mild differences, with the supernova mode (shown in orange) showing a consistently higher $A_{\mathrm{v}}$ than the fiducial model. However, the scatter between the modes is comparable to these differences. We attribute these differences to the sample of galaxies changing due to the stellar mass cut between feedback modes. This was also described in \citet{Herle2026a}, where it was already shown that once the halo mass dependence of the alignment signal is accounted for, feedback does not affect the alignment of galaxies within the uncertainties of the \pkg{FLAMINGO} measurements. In addition, voids are known to be largely immune to baryonic physics, which was also explored by \citet{Paillas2017} in the EAGLE simulation suite \citep{Schaye2015}. This has also been corroborated in the Magneticum suite by \citet{Schuster2024}. Thus, our result that $A_{\mathrm{v}}$ and $b_{\mathrm{v}}$ across the feedback variations are consistent with each other is in line with the literature. 

Having characterised the alignment amplitude using void-galaxy correlations, we next compare our measurements with the conventional galaxy-galaxy alignment statistic, $w_{\mathrm{g}+}$, measured for the 2.8 Gpc box. We checked for consistency with the results of \citet{Herle2026a}, and this comparison is shown in Fig. \ref{fig:nla_comp}. We fit $w_{\mathrm{g}+}$ measured for central LRGs between the scales 30-100 Mpc, using the same modelling setup as was described in \citet{Herle2026a}. We see that the constraints on the alignment amplitude for each void radius bin are comparable to that obtained for the $w_{\mathrm{g}+}$ fit. Since both measurements probe the intrinsic alignment of the same galaxy population, their inferred alignment amplitudes should be comparable with each other. This consistency-test was also  made in \citet{Vielzeuf2026} with results from \citet{Paviot2026a}. In the case of the 15-20 $h^{-1}$Mpc bin, we attribute the mild differences to the fact that the assumption that $b_\mathrm{v}$ is a constant within a single bin is not strictly true. This is also reflected in the reduced chi-squared value for the fit in that bin shown in Fig.\ \ref{fig:wvp_all}. This test is useful in assessing the validity of our measurement from the void-galaxy signal, although an exact match is not expected given the different scales probed by the two methods.

An important assumption in our modelling is that galaxies inside and outside voids share the same alignment amplitude, for a given void radius. With this setup, we achieved a reasonable fit to the data, hinting that further model complexity is not yet required for the statistics we have in this work. With better statistics, however, the model may require having different alignment amplitudes for the two regimes. In this case we would need to also include a measurement of the void-matter cross-correlation, $\xi_{\mathrm{vm}}$, in order to break the degeneracy between the alignment amplitudes $A_{1\mathrm{v}}$, $A_{2\mathrm{v}}$ and $b_{\mathrm{v}}$. Note that since $b_{\mathrm{v}}$ can also be negative, we cannot use $\xi_{\mathrm{vv}}$ to break the degeneracy because it only constrains $b_{\mathrm{v}}^2$. Given the statistical limitations of this work, this additional model complexity is not warranted, and we leave this for future work.

\subsection{Comparison with literature}

\citet{Ichikawa2026} recently presented a study on how environmental density influences halo alignments in gravity-only simulations. They found that haloes in lower-density environments are more strongly aligned than haloes in higher-density environments, at the same halo mass. In contrast, this work focused on the galaxy alignment signal around voids specifically, and presented a setup that could potentially be applied to observations. \citet{dAssignies2022} were the first to attempt a measurement of the alignment of red galaxies around voids; however, they did not find a statistically significant detection in the Sloan Digital Sky Survey data. They developed the theoretical setup required to model such a signal, which was then used by \citet{Vielzeuf2026} on the \textit{Euclid} Flagship simulation \citep{Castander2025}. They presented the first detection of this signal in a gravity-only simulation, and also studied the redshift evolution of the void-galaxy alignment amplitude for the voids with 10 $< R_{\mathrm{v}} <$ 15 $h^{-1}$Mpc. Our work is consistent with these previous simulation-based studies, and improves on them by showing that this signal persists in hydrodynamical simulations. We further showed the variation of the alignment amplitude with void radius, as well as the impact of feedback variations. Crucially, we also confirm that the same amplitude within underdense (galaxies inside voids) and overdense  regions can describe the signal even when baryonic effects are taken into account.

Recently, \citet{Murray2026} presented compelling evidence that blue disc galaxies align tangentially towards overdensities, with a $\sim 22\sigma$ detection of this signal. Notably, they also describe how the alignment of red spheroids (similar to our LRG sample, but with an additional Sérsic index cut) switches sign from being negative in voids to positive around overdensities. Moreover, they also found that the alignment of red spheroids around voids can be well described with linear theory, and that this sample has the same alignment amplitude inside and outside voids. Thus, the results presented in this work are consistent with observations as well.
 
\section{Discussion \& Conclusions}
\label{sect:disc_conc}

Void cosmology is a highly complementary cosmological probe given its insensitivity to baryonic physics and other non-linear effects. However, IA can bias the void-size function and void profiles \citep{Ferlito2026}, and a better understanding of the void-galaxy alignment signal is required in order to mitigate the bias for ongoing surveys like \textit{Euclid}, LSST and the Nancy Grace Roman Space Telescope. The goal of this work is to develop and test the measurement and modelling of galaxy alignments around cosmic voids. Building upon previous work in gravity-only simulations, we validate this approach in hydrodynamical simulations. Using the FLAMINGO hydrodynamical simulations, we investigate void-galaxy alignments and the potential impact of baryonic physics on this signal. Our void sample spans a broad range of representative void radii (Figs.\ \ref{fig:Rv_distribution} and \ref{fig:void_size_function}) with the majority of voids having a void radius $\sim$ 15 $h^{-1}$Mpc. Splitting the sample into void radii bins and measuring $w^\mathrm{I}_{\mathrm{v}+}$ in the ISR and LSR regimes produces non-zero signals, shown in Fig.\ \ref{fig:wvp_all}. 

This represents the first detection of the projected void-galaxy alignment signal in hydrodynamical simulations. We find that a common alignment amplitude provides a reasonable description of the signal in both the ISR and LSR, showing that the assumption that the two populations have similar alignment strengths is reasonable. The inferred void bias varies strongly with void radius, transitioning from positive to negative values around $R_\mathrm{v}\sim20 \ h^{-1}\mathrm{Mpc}$, consistent with previous measurements \citep{Hamaus2014c}. In contrast, the alignment amplitude exhibits only a mild dependence on void radius. Finally, we find no significant dependence of either parameter on baryonic feedback, within the uncertainties on void measurements in the 1 Gpc \pkg{FLAMINGO} variations.

Our results indicate that the void-galaxy alignment signal could be useful in characterising the alignment of galaxies around voids directly, potentially being modelled jointly with weak lensing void statistics like the void-size function or profile. Moreover, this method also validates the use of this signal to probe the large-scale void bias, which we find recovers the values from gravity-only simulations. Overall, our results indicate the importance of void-galaxy IA and provide a path towards mitigating this bias.

One aspect of IA that has not received much attention in either observational or simulation analyses is the question of how environment influences galaxy alignment \citep[although see][for a study on halo alignments]{Ichikawa2026}. For example, one key question is whether galaxy alignments change over cosmic history, or whether they are established at an earlier time and do not evolve significantly after that. Galaxies that formed in underdense regions of the universe were more isolated, and hence might have retained their primordial alignment as they followed different environmental pathways compared to galaxies that formed in overdense regions \citep{Ichikawa2026}. Galaxies that evolved in overdense regions were subjected to several processes that could have influenced their alignment, like merger activity and feedback. In this work, we showed that the same alignment amplitude describes the two populations well. 

Upcoming surveys such as \textit{Euclid}, LSST and Roman will provide the statistical power to investigate void-galaxy alignments over a much wider range of environments and redshifts. Overlap with spectroscopic surveys could allow a direct test of the environmental dependence of IA in observational data. A direct test of this in observational data would be key to elucidating the mechanisms that drive IA.

\begin{acknowledgements}
AH thanks Dennis Neumann for valuable discussions. AH acknowledges support by NWO through the Dark Universe Science Collaboration (OCENW.XL21.XL21.025). 

NEC acknowledges support from the project ``A rising tide: Galaxy intrinsic alignments as a new probe of cosmology and galaxy evolution'' (with project number VI.Vidi.203.011) \footnote{https://www.nwo.nl/projecten/lsvtr90123} of the Talent programme Vidi which is (partly) financed by the Dutch Research Council (NWO). 

HH acknowledges funding from the European Research Council (ERC) under the European Union's Horizon 2020 research and innovation program (Grant agreement No. 101053992).

This work used the DiRAC@Durham facility managed by the Institute for Computational Cosmology on behalf of the STFC DiRAC HPC Facility (www.dirac.ac.uk). The equipment was funded by BEIS capital funding via STFC capital grants ST/K00042X/1, ST/P002293/1, ST/R002371/1 and ST/S002502/1, Durham University and STFC operations grant ST/R000832/1. DiRAC is part of the National e-Infrastructure. 

This work was done using PYTHON (\url{http://www.python.org}), employing the packages NUMPY \citep{Harris2020}, MATPLOTLIB \citep{Hunter2007}, SCIPY \citep{Scipy2020} and CCL \citep{Chisari2019}.

\end{acknowledgements}

\bibliographystyle{aa} 
\bibliography{main} 

\begin{appendix}
\section{Impact of modelling choices}
\label{app:modelling_choices}

\begin{figure}
    \centering
    \includegraphics[scale=0.45]{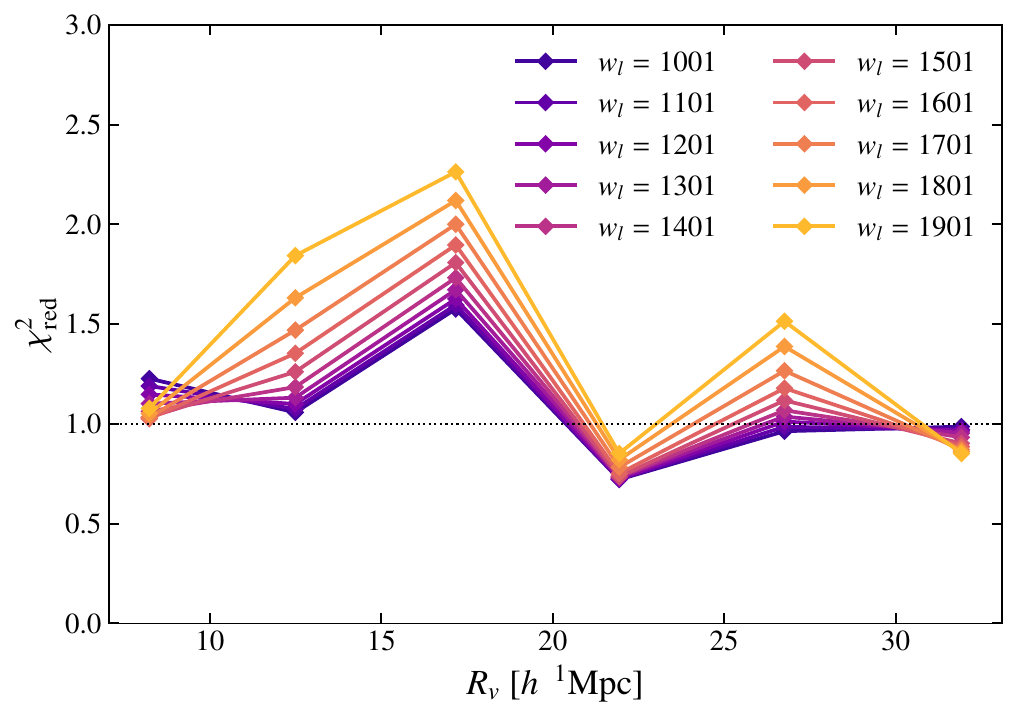}
    \caption{The variation of the reduced chi-squared with mean void-radius of the model fits for various choices of the smoothing length applied to the void-profile to fit the ISR term.}
    \label{fig:chi_squared_comp}
\end{figure}

\begin{figure}    
    \centering
    \includegraphics[scale=0.35]{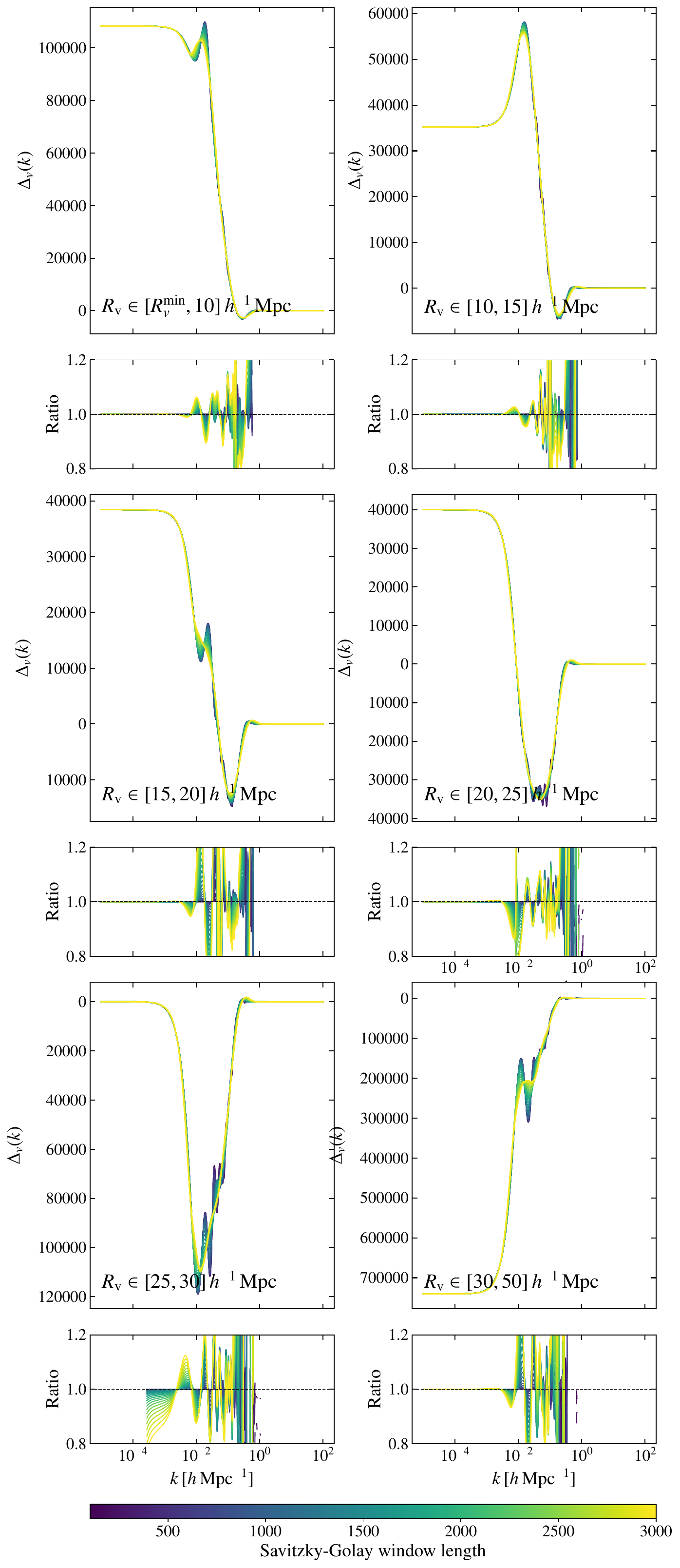}
    \caption{The effect of window length of the Savitzky-Golay filter on the void profile $\xi_{\mathrm{vm}}$, for the void radii bins of the 2.8 Gpc box. There is clearly an optimal window length where the noise is suppressed but the main features of the signal necessary to achieve a good fit are still present.}
    \label{fig:smoothing_scale}
\end{figure}

In this Appendix, we discuss how various choices in the modelling pipeline affect results. Given a method of computing the void-profile, the signal needs to be smoothed before using it in the model to avoid spurious features. We employed the Savitzky-Golay filter \citep{Savitzky1964}, for which a window length needs to be chosen. The effect of window length on the reduced chi-squared of the model is shown in Fig. \ref{fig:chi_squared_comp}. We see that the choice of window length does impact the model fits, which can be understood further by examining the effect of smoothing on the void-profile in Fourier space in Fig. \ref{fig:smoothing_scale}. Beyond a window length of 2001, legitimate features of the void-profile are missed, most notably for the larger voids. Comparing the two figures, a window length of 1501 is suitable for our application. 

\begin{figure*}
    \centering
    \includegraphics[scale=0.35]{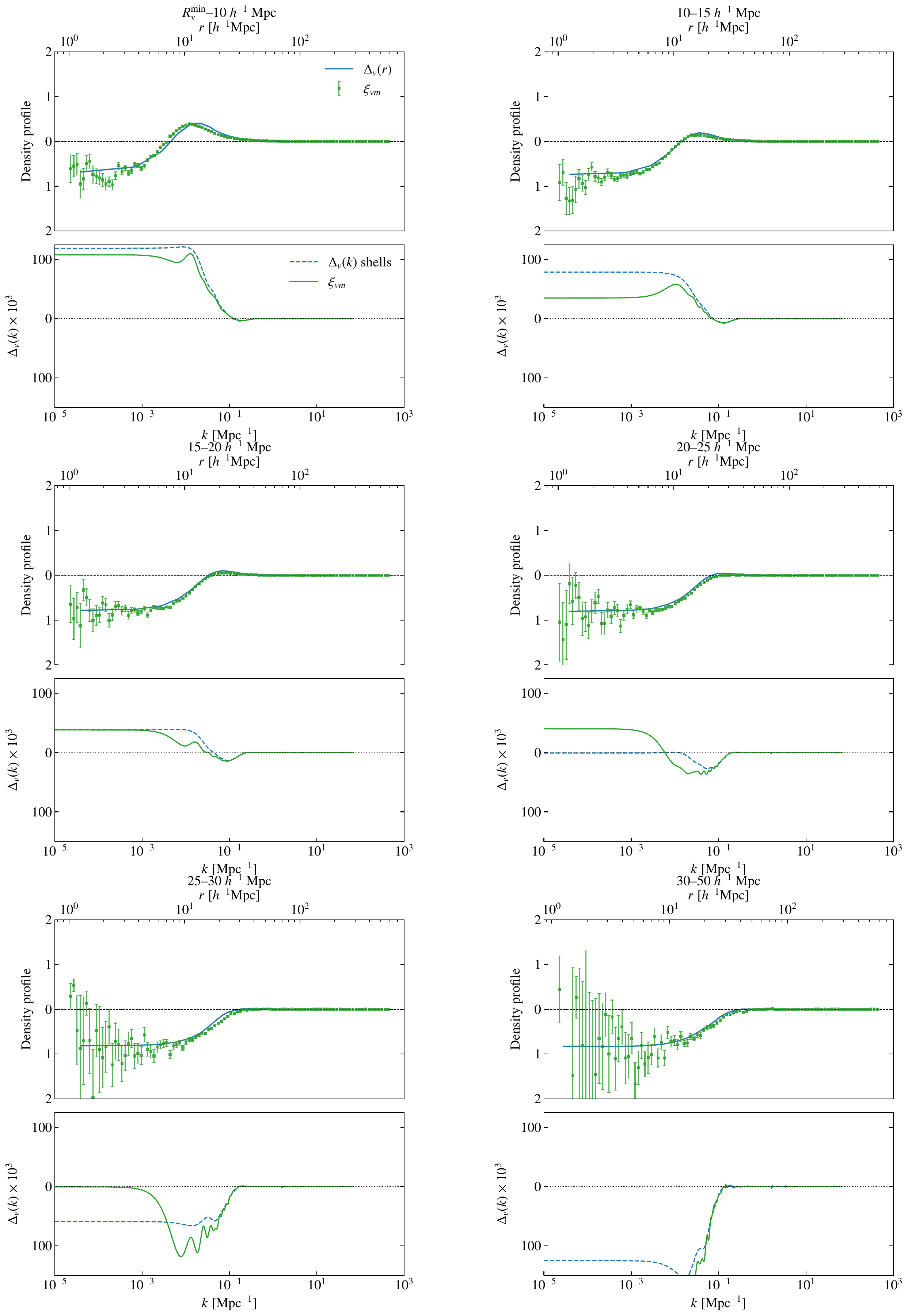}
    \caption{Top panel: A comparison between the void profiles computed with two different methods: by counting particles within spherical shells around the void centre (in blue) and by calculating the void-matter correlation function (in green), for different $R_v$ bins of the 2.8 Gpc box. The error bars for $\xi_{\mathrm{vm}}$ are estimated using the JK method. The shaded region around the shell profiles denote the standard error, $\sigma/N_{\mathrm{v}}$. In principle, these two methods of estimating the void profile should retrieve the same results, however in practice there are differences. The bottom panel shows the Hankel transform of the profiles in the top panel. }
    \label{fig:void_profile_comp}
\end{figure*}

One important aspect of the ISR term in Eqn. \ref{eqn:isr_term} is the void-profile, $\Delta_{\mathrm{v}}$. We compare two ways of computing it: (i) by counting matter particles in concentric spherical shells around the void centre and computing the density in each separation bin, and (ii) by measuring the void-matter cross-correlation function, $\xi_{\mathrm{vm}}$. These two methods can be shown to be theoretically identical, but in practice, give slightly different profiles. Since $\xi_{\mathrm{vm}}$ is calculated using the estimator in Eqn. \ref{eqn:xi_gg}, it naturally captures box geometry effects as it normalises the measurement with the random catalogue. This is illustrated in the top panel of Fig. \ref{fig:void_profile_comp}. The void profiles computed via both methods are shown, for each void radius bin of the 2.8 Gpc void sample. The two methods produce identical profiles down to a few Mpc, at which point the scatter in the $\xi_{\mathrm{vm}}$ points is very large. Of note is the fact that the peak in the profile for the void radii bins $R^{\mathrm{min}}_v$-10, 10-15 and 15-20 $h^{-1}$Mpc occurs at the same $r$, indicating that both methods correctly find the same compensation wall feature.

The difference in scatter in both profiles is expected, given that both methods have different ways of measuring the uncertainty. For the shell-method, we stacked profiles of each void in a radius bin, and showed the mean profile. Given the standard deviation $\sigma$ for $N_{\mathrm{v}}$ voids, the shaded regions show the standard error, $\sigma/\sqrt{N_{\mathrm{v}}}$ for each profile. This is identical to the approach of \citet{Hamaus2014b}. For the $\xi_{\mathrm{vm}}$ profile, the scatter comes from the covariance calculated from the JK patches of the simulation box. 

In the bottom panel of Fig. \ref{fig:void_profile_comp}, the Hankel transform of both profiles from the plot above are shown. Clearly, small differences in the profile at small $r$ make significant changes to the profile used in the model. In the literature, there is no consensus as to which profile method to use, and we highlight this important issue here as it does impact the best-fit model. Although the concentric shell method is commonly used, we found worse model fits with this method. Moreover, $\xi_{\mathrm{vm}}$ can be calculated within our estimator setup, allowing us to consistently measure the joint covariance. Hence, we choose this method for our modelling setup.

\end{appendix}
\end{document}